\documentclass[trackchanges, twocolumn]{aastex701}
\usepackage{comment}
\usepackage{amsmath} 
\usepackage{bm}
\usepackage{mathrsfs}
\usepackage{subcaption}
\usepackage{afterpage}
\usepackage{placeins}
\usepackage{booktabs}

\begin{document}

\title{Lepton Loading and Radio Loudness of Active Galactic Nucleus Jets}

\author[orcid=0009-0000-1257-5133]{Rin Oikawa}
\affiliation{Astronomical Institute, Graduate School of Science, Tohoku University, Sendai 980-8578, Japan}
\email[show]{oikawa.rin@astr.tohoku.ac.jp} 

\author[orcid=0000-0002-7114-6010]{Kenji Toma} 
\affiliation{Astronomical Institute, Graduate School of Science, Tohoku University, Sendai 980-8578, Japan}
\affiliation{Frontier Research Institute for Interdisciplinary Sciences, Tohoku University, Sendai 980-8578, Japan}
\email{toma@astr.tohoku.ac.jp}

\author[orcid=0000-0003-2579-7266]{Shigeo S. Kimura}
\affiliation{Astronomical Institute, Graduate School of Science, Tohoku University, Sendai 980-8578, Japan}
\affiliation{Frontier Research Institute for Interdisciplinary Sciences, Tohoku University, Sendai 980-8578, Japan}
\email{shigeo@astr.tohoku.ac.jp}

\begin{abstract}

The origin of radio-emitting leptons in active galactic nucleus (AGN) jets remains uncertain. Magnetic reconnection near the black hole can generate high-energy photons that interact to produce electron--positron pairs. In our previous work, general relativistic ray-tracing calculations showed that this mechanism can supply sufficient leptons to explain the radio emission of M87 jet in a magnetically arrested disk (MAD).
In this Letter, we perform a systematic parameter survey and develop a semi-analytic model that reproduces the numerical results. Our model predicts a strong dependence of the jet radio luminosity on the mass accretion rate and the magnetic flux threading the horizon. We find that the observed radio luminosities of radio-loud AGNs with spatially resolved jets are consistent with the MAD state, whereas the weak radio emission from AGNs without spatially resolved jets can be explained by the standard and normal evolution (SANE) state. For Sgr~A*, the extremely low accretion rate leads to inefficient pair loading even in the MAD, consistent with the nondetection of a persistent radio jet. Future high-resolution VLBI observations, combined with simultaneous observations from X-rays to TeV gamma rays, could help identify the origin of leptons in black hole jets.

\end{abstract}


\section{Introduction} 

Some active galactic nuclei (AGNs) launch highly collimated jets that produce bright radio emission. These jets are thought to be powered by the Blandford--Znajek (BZ) mechanism, which extracts black hole rotational energy electromagnetically and drives a Poynting-flux-dominated outflow \citep{Blandford1977,Komissarov2004,McKinney2004,Porth2019,Toma2025}. However, the origin of the plasma in these jets remains an open question. Their lepton content plays a key role in determining the strength of both synchrotron emission and inverse Compton scattering \citep{Ghisellini15,Kino15}.

Photon–photon pair production ($\gamma\gamma\to e^+e^-$) has been widely explored as a mechanism for supplying leptons to Poynting-flux-dominated jets \citep{Beskin1992,Levinson2011,Moscribradzka11,Kisaka20,Kin2024,Kin2026}. Nonaxisymmetric magnetic reconnection near the black hole is a promising source of high-energy photons for this process \citep{Ripperda2022,Kimura2022}. Using general relativistic ray tracing, \citet{Oikawa2026} demonstrated that this mechanism can supply sufficient pairs to account for the observed radio emission from M87 jet in the magnetically arrested disk (MAD) state \citep{Narayan2003,Tchekhovskoy2011}. They also found that pairs are injected predominantly near 
the jet boundary, consistent with the limb-brightened 
structures observed in various AGN jets 
\citep{Junor1999,Giroletti2004,Piner2010,Nagai2014,
Hada2016,Boccardi2016,Giovannini2018,Boccardi2019,
Bruni2021,Janssen2021,Lu2023,Park2024,Kim2025}. However, the dependence of the pair injection rate on the black hole mass $M_{\rm BH}$, mass accretion rate $\dot m$, spin $a$, and horizon-threading magnetic flux $\Phi_{\rm BH}$ has not been systematically explored. 

In this Letter, we perform a systematic parameter study using the ray-tracing method developed by \citet{Oikawa2026} and derive a semi-analytic model for pair-loading rate. For a nonthermal power-law index of $p_{\rm tail}<3$, we obtain a simple scaling relation for the specific radio luminosity, $L_\nu/M_{\rm BH}^{3/2}\propto\dot m^{5/2}\Phi_{\rm BH}^{5}$. We show that this model can explain the various radio luminosities of AGN jets in terms of $\Phi_{\rm BH}$ and $\dot{m}$. Throughout this Letter, we adopt the notation $Q_x=Q/10^x$ in cgs units, except for the BH mass, for which $M_x=M/(10^x M_\odot)$.

\section{Model and method}\label{sec:model}

Here, we briefly review the radiative reconnection model and the general relativistic calculation of pair production. For details, see Sections 2 and 3 of \citet{Oikawa2026}. We adopt the Kerr metric $g_{\mu\nu}$ which is characterized by two parameters: the black hole mass $M_{\rm BH}$, and the dimensionless spin parameter $|a|<1$.

\begin{figure*}[t]
\centering
\includegraphics[width=\textwidth]{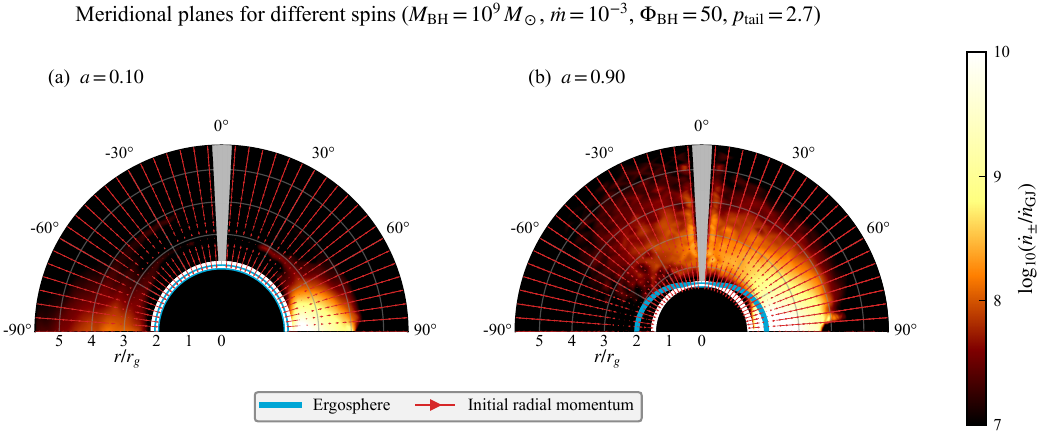}
\caption{Spatial distribution of $e^{\pm}$ pairs injected into the black hole jet by radiative magnetic reconnection, shown on the meridional plane at $\varphi=0$. The adopted parameters are $M_{\rm BH}=10^9M_\odot$, $\dot m=10^{-3}$, $\Phi_{\rm BH}=50$, and $p_{\rm tail}=2.7$. The left and right panels show the cases with spins $a=0.1$ and $a=0.9$, respectively. The colormap shows the multiplicity, defined as the ratio of the pair injection rate $\dot{n}_{\pm}$ to $\dot{n}_{\rm GJ}=n_{\rm GJ}(c/r_g)$, where $n_{\rm GJ}\approx aB/(8\pi e r_H)$ is the Goldreich--Julian number density evaluated at the center of the reconnection region. Because the photon geodesic equations become singular on the black hole rotation axis ($\theta=0$), this region is masked in gray. The blue line indicates the ergosphere, and the red arrows show the radial velocity vectors. Varying $M_{\rm BH}$, $\dot m$, $\Phi_{\rm BH}$, or $p_{\rm tail}$ changes only the normalization of $\dot n_{\pm}/\dot n_{\rm GJ}$, while leaving the shape of its spatial distribution nearly unchanged.}
\label{fig:Spatial distribution}
\end{figure*}

\subsection{Photon Source: Radiative Reconnection Model}\label{subsec:MR model}

Recent high-resolution simulations show that a nonaxisymmetric reconnection layer forms in the equatorial plane near the black hole \citep{Ripperda2022}. We model this layer as a localized patch of size $l_{\rm rec}=f_l r_g$, where $r_g=GM_{\rm BH}/c^2$ is the gravitational radius, $G$ is the gravitational constant, $c$ is the speed of light and $f_l$ is the dimensionless parameter. We adopt $f_l=2$ \citep{Ripperda2022,Kimura2022}.

The magnetic energy dissipation rate in the reconnection layer is
\begin{equation}
    {L}_{\rm rec}=\int_{S_{\rm rec}}{\beta}_{\rm rec}c\frac{{B}(r)^2}{4\pi}\,dS, \label{eq:released energy}
\end{equation}
where $S_{\rm rec}=l_{\rm rec}^2$ is the area of reconnection layer, ${\beta}_{\rm rec}\approx0.1$ is the reconnection speed in the kinetic regime \citep[e.g.,][]{Guo2020,Chernoglazov2023}, and ${B}$ is the upstream magnetic field strength. A significant fraction of this energy is converted into nonthermal particles, depending on the background magnetic field. Following \citet{Kimura2022}, we adopt a magnetic field configuration with $|B_r|\sim|B_\varphi|\propto r^{-2}$ and normalize its strength using $\Phi_{\rm BH}$. GRMHD simulations typically yield $\Phi_{\rm BH}\gtrsim30$ in MAD states \citep{Tchekhovskoy2011}. The magnetic field strength at the horizon is
\begin{equation}
\begin{aligned}
B_H &\simeq
\left(
\frac{\dot{M} c\,\Phi_{\rm BH}^{2}}
{16\pi^{2}r_H^{2}}
\right)^{1/2}\\
&\approx 1.7\times10^3\,
M_{\rm BH,9}^{-1/2}\dot{m}_{-3}^{1/2}
\Phi_{\rm BH,1.7}x_H^{-1}\;{\rm G},
\end{aligned}
\label{eq:Magnetic field}
\end{equation}
where \(r_H=r_g(1+\sqrt{1-a^2})\equiv x_Hr_g\) is the horizon radius,  $\dot{M}=\dot{m}\dot{M}_{\rm Edd}=1.4\times10^{26}\,{\dot{m}}M_{\rm BH,9}\,{\rm g\,s^{-1}}$ is the mass accretion rate, and $\dot{M}_{\rm Edd}$ is the Eddington accretion rate.

We assume that the dissipated power is radiated through synchrotron emission in the fast-cooling regime \citep{Kimura2022,Oikawa2026}. Motivated by PIC simulations \citep{Cerutti2014,Chernoglazov2023}, we adopt a broken power-law particle distribution\footnote{We consider only the weak-cooling regime, $\sigma<\gamma_{\rm syn}$. The available plasma may become insufficient to carry the current required to maintain a quasi-steady reconnection layer in the strong-cooling regime, $\sigma>\gamma_{\rm syn}$ \citep{Oikawa2026}.
}:
\begin{equation}
\frac{dN}{d\gamma}
\propto
\begin{cases}
\gamma^{-2}
& (1\leq\gamma\leq\sigma), \\[3pt]
\gamma^{-p_{\rm tail}}
& (\sigma\leq\gamma\leq\gamma_{\rm syn}),
\end{cases}
\label{eq:particle_distribution}
\end{equation}
where
\begin{equation}
    \gamma_{\rm syn} =\sqrt{\frac{6\pi e\beta_{\rm rec}}{\sigma_T B}}
\end{equation} 
is the synchrotron-cooling-limited Lorentz factor, and
\begin{equation}
\label{eq:sigma_parameter}
\sigma
=
\frac{B^2}{4\pi n_\pm m_ec^2}
\end{equation}
is the upstream magnetization.
Here, $\sigma_T$ is the Thomson cross section, $n_\pm$ is the upstream pair number density, and $p_{\rm tail}$ is the power-law index of the high-energy tail. We consider $p_{\rm tail}=2.7$, 3.5, and 5.0. The resulting synchrotron spectrum is approximated as
\begin{equation}
I_{E_{\gamma}}
\propto
\begin{cases}
\left(E_{\gamma}/E_{\gamma,\sigma}\right)^{-1/2}
& (E_{\gamma}<E_{\gamma,\sigma}), \\[3pt]
\left(E_{\gamma}/E_{\gamma,\sigma}\right)^{(1-p_{\rm tail})/2}
& (E_{\gamma,\sigma}\leq E_{\gamma}<E_{\gamma,\rm syn}),
\end{cases}
\label{eq:Photon_spectrum}
\end{equation}
where
$E_{\gamma,\sigma}
=heB\sigma^2/(2\pi m_e c)
\simeq 1.2\,B_3\sigma_4^2\,\mathrm{keV}$
and
$E_{\gamma,\rm syn}
=heB\gamma_{\rm syn}^2/(2\pi m_e c)
\simeq16\,\beta_{\rm rec,-1}\,\mathrm{MeV}$.
We assume isotropic photon emission in the local drift frame, where the background electric field vanishes\footnote{Anisotropic photon emission has little effect on the total pair injection rate, and pair production remains concentrated near 
the reconnection region \citep{Oikawa2026}.}.

\subsection{Numerical Method Based on Ray Tracing}\label{subsec:Method}
We calculate the pair-production rate on a spherical grid $(r,\theta,\varphi)$ covering $r_H<r\leq4r_H$, $-\pi/2\leq\theta\leq\pi/2$, and $0\leq\varphi\leq2\pi$, with a resolution of $N_r\times N_\theta\times N_\varphi=25\times21\times60$.
The emitting reconnection layer is modeled as a rectangular region spanning
$1.1r_H\leq x\leq1.1r_H+l_{\rm rec}$
and
$-l_{\rm rec}/2\leq y\leq l_{\rm rec}/2$,
with its center located on the $\varphi=0$ plane.

From each grid point, we trace photons backward along 7,200 directions distributed isotropically in the zero-angular-momentum observer frame. For trajectories intersecting the reconnection layer, we obtain the local photon distribution from Equation~\eqref{eq:Photon_spectrum} using the conservation of the distribution function along geodesics, including relativistic energy shifts.
We calculate the local pair-production rate $\dot n_\pm$ by integrating the photon distribution functions over the momenta of both photons, weighted by the collision-angle and energy dependent Breit--Wheeler cross section. Integration over the computational volume gives the total pair-production rate,
\begin{equation}
\dot{N}_{\pm}
=
\int_{r>r_H}
\dot{n}_{\pm}\sqrt{-g}\,d^3x,
\label{eq:total_pair_rate}
\end{equation}
where $g$ is the determinant of $g_{\mu\nu}$.
The upstream magnetization $\sigma$ is determined self-consistently by pair loading \citep{Hakobyan2019}. We evaluate Equation~\eqref{eq:sigma_parameter} at $z=10^{-4}r_g$ above the center of the reconnection layer, assuming an upstream pair density of $n_\pm\simeq\dot n_\pm r_g/c$. Starting from a trial magnetization $\sigma_{\rm tr}$, we iteratively calculate the pair-production rate and update $\sigma$ until
\begin{equation}
\left|
\frac{\sigma}{\sigma_{\rm tr}}-1
\right|
<0.01.
\label{eq:method for magnetization parameter}
\end{equation}

\begin{figure*}[t]
\centering
\includegraphics[width=\textwidth]{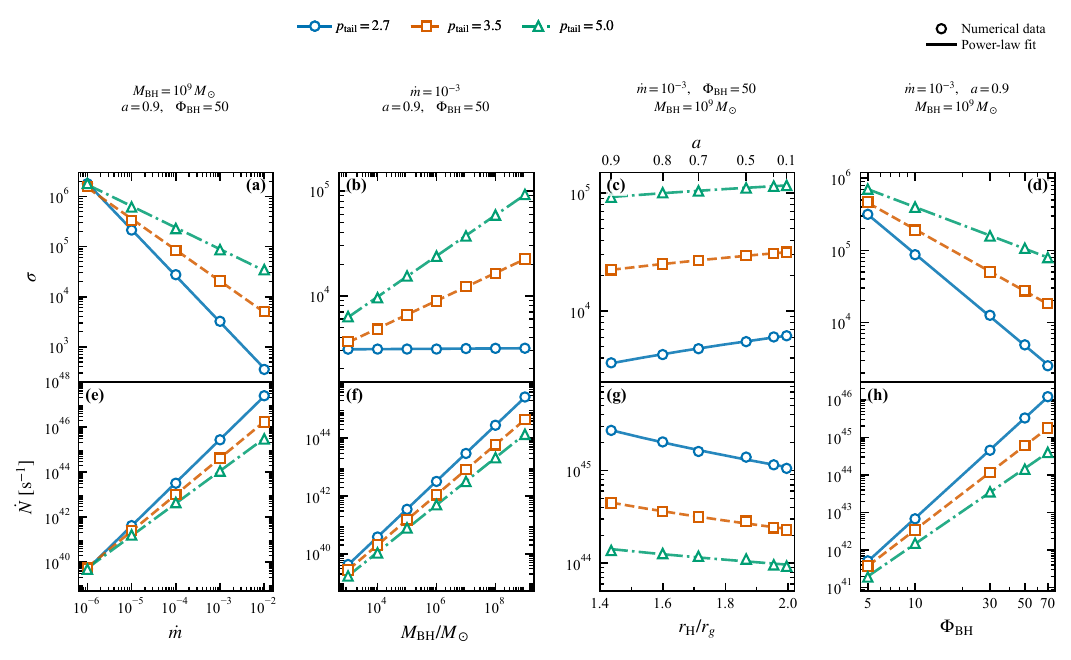}
\caption{Self-regulated magnetization $\sigma$ and total pair production rate $\dot{N}_{\pm}$ as functions of the mass accretion rate $\dot{m}$, black hole mass $M_{\rm BH}$, spin $a$ (represented by the horizon radius $r_{\rm H}$), and magnetic flux $\Phi_{\rm BH}$. The open symbols show the numerical results for $p_{\rm tail}=2.7$ (blue circles), $3.5$ (orange squares), and $5.0$ (green triangles). These results are well described by the analytical scaling relations shown as lines.}
\label{fig:scaling law}
\end{figure*}

\section{Lepton Loading across Black Hole Systems}\label{sec:results}

Figure~\ref{fig:Spatial distribution} shows the spatial distribution of pair production for black holes with low and high spins of $a=0.1$ and $0.9$, respectively. In both cases, pairs are produced predominantly near the jet boundary, consistent with the limb-brightened structure observed in AGN jets. In the high-spin case, the frame dragging effect makes the photon geodesics more complex, leading to pair production over a broader region. Varying the other parameters primarily changes the normalization of the pair-production rate, leaving its spatial distribution nearly unchanged. This is because these parameters affect the photon distribution function but not the photon geodesics.

Figure~\ref{fig:scaling law} summarizes the parameter dependence of $\sigma$ and $\dot N_\pm$. The numerical results reveal two main features.

(i) At fixed spin, the analytical scalings derived in Appendix~\ref{Appendix:analytic scaling} reproduce the numerical dependence of $\sigma$ and $\dot N_\pm$ on $\dot m$, $M_{\rm BH}$, and $\Phi_{\rm BH}$. This agreement suggests that pair production near the reconnection layer dominates the volume-integrated rate \citep{Kimura2022,Kuze2024} and that relativistic effects do not significantly alter the leading scalings.

(ii) $\sigma$ and $\dot N_\pm$ depend relatively weakly on black hole spin (see panels (c) and (g) of Figure~\ref{fig:scaling law}). Their spin dependences are well described by power laws in the dimensionless horizon radius $x_H=r_H/r_g$: $\sigma\propto x_H^{\beta_\sigma}$ and $\dot N_\pm\propto x_H^{\beta_\pm}$, with $(\beta_\sigma,\beta_\pm)=(-1.6,-2.8)$, $(-1.0,-2.0)$, and $(-0.7,-1.2)$ for $p_{\rm tail}=2.7$, $3.5$, and $5.0$, respectively. Because $x_H$ varies only from 1 to 2, spin changes the total pair-production rate by at most a factor of several, despite its substantial influence on the spatial distribution (Figure~\ref{fig:Spatial distribution}).

Combining the analytical scalings with the numerical results, we obtain the following expressions for the self-regulated magnetization $\sigma$ and the total pair-production rate $\dot N_\pm$:
\begin{equation}
\begin{aligned}
 \sigma &\simeq
 1.7\times10^6
 \left(\frac{x_H}{1.44}\right)^{\beta_\sigma}
 \\[3pt]
 &\quad\times
 \begin{cases}
  \dot m_{-6}^{-1}\Phi_{\rm BH,1.7}^{-2}
  & (p_{\rm tail}<3),\\[5pt]
  M_{\rm BH,9}^{\frac{p_{\rm tail}-3}{4p_{\rm tail}-10}}
  \dot m_{-6}^{\frac{1-p_{\rm tail}}{4p_{\rm tail}-10}}
  \Phi_{\rm BH,1.7}^{\frac{1-p_{\rm tail}}{2p_{\rm tail}-5}}
  & (p_{\rm tail}>3),
 \end{cases}
\end{aligned}
\label{eq:semi_sigma}
\end{equation}
and
\begin{equation}
\begin{aligned}
 \dot N_\pm &\simeq
 5.0\times10^{39}\,{\rm s}^{-1}
 \left(\frac{x_H}{1.44}\right)^{\beta_\pm}
 \\[3pt]
 &\quad\times
 \begin{cases}
  M_{\rm BH,9}\dot m_{-6}^{2}\Phi_{\rm BH,1.7}^{4}
  & (p_{\rm tail}<3),\\[5pt]
  M_{\rm BH,9}^{\frac{3p_{\rm tail}-7}{4p_{\rm tail}-10}}
  \dot m_{-6}^{\frac{5p_{\rm tail}-11}{4p_{\rm tail}-10}}
  \Phi_{\rm BH,1.7}^{\frac{5p_{\rm tail}-11}{2p_{\rm tail}-5}}
  & (p_{\rm tail}>3).
 \end{cases}
\end{aligned}
\label{eq:semi_total}
\end{equation}

\section{The Radio Loudness of AGN Jets}
\label{sec:discussion}

\subsection{Analytic Model of Radio Luminosity}\label{sec:Brightness}

The injected pairs can be accelerated by electromagnetic forces associated with the BZ process \citep{Komissarov2009,Lyubarsky2009,Nakamura2018} or by thermal pressure gradients resulting from synchrotron self-absorption\footnote{At low black hole spin, the stagnation surface may be located farther out, limiting the escape of pairs injected inside it \citep{Nakamura2018}. Synchrotron self-absorption may heat these pairs to relativistic temperatures and enable them to join the outflow \citep{Kimura2022,Oikawa2026}. We assume that most of the injected pairs contribute to the jet.} \citep{Kimura2022,Oikawa2026}. Subsequent energy dissipation within the jet can energize the leptons, producing synchrotron emission. We estimate the resulting luminosity as
\begin{equation}
L_{\rm syn}=f_{\rm rad}\dot N_\pm T_{\rm dur}P_{\rm syn},
\label{eq:synchrotron power}
\end{equation}
where $f_{\rm rad}$ is a radiative efficiency factor, $T_{\rm dur}=l_{\rm rec}/(\beta_{\rm rec}c)\simeq10^5\,f_{l,0.3}M_{\rm BH,9}\beta_{\rm rec,-1}^{-1}\ {\rm s}$ is the reconnection duration {\citep{Figueiredo2026,Mehlhaff2026}, and $P_{\rm syn}=B_{\rm em}\sigma_T\nu_{\rm syn}m_ec^2/(3e)$ is the synchrotron power per electron. Here, $\nu_{\rm syn}$ and $B_{\rm em}$ are the characteristic synchrotron frequency and magnetic field strength at the emission radius $r_{\rm em}$, respectively, both measured in the lab frame.
Equation~\eqref{eq:synchrotron power} remains valid for relativistic jets because transforming the toroidal magnetic field strength and photon frequency to the comoving frame reduces the synchrotron power by a factor of $\Gamma_j^{-2}$, which is exactly compensated by the factor of $\Gamma_j^2$ in the transformation of the luminosity to the lab frame \citep{Sikora1997}, where $\Gamma_j$ is the jet Lorentz factor.
Assuming that the toroidal magnetic field dominates in the distant jet, we approximate the field strength as
$B_{\rm em} \simeq B_{H}
({r_{\rm em}\sin\theta_j}/{r_H})^{-1}$, where $\theta_j\approx0.1\,{\rm rad}$ is the jet opening angle. 
Using Equations~\eqref{eq:Magnetic field} and \eqref{eq:semi_total}, we can rewrite Equation~\eqref{eq:synchrotron power} as
\begin{equation}
\begin{aligned}
 L_{\nu}&\approx\frac{L_{\rm syn}}{\nu_{\rm syn}}
 \simeq
 5.5\times10^{22}\,{\rm erg\,s^{-1}\,Hz^{-1}} \left(\frac{x_H}{1.44}\right)^{\beta_\pm}\left(\frac{r_{\rm em}}{10^3r_g}\right)^{-1}
 \\[3pt]
 &\quad\times  f_{\rm rad}
 \begin{cases}
  M_{\rm BH,9}^{3/2}
  \dot m_{-6}^{5/2}
  \Phi_{\rm BH,1.7}^{5}
  & (p_{\rm tail}<3),\\[5pt]
  M_{\rm BH,9}^{\frac{5p_{\rm tail}-12}{4p_{\rm tail}-10}}
  \dot m_{-6}^{\frac{7p_{\rm tail}-16}{4p_{\rm tail}-10}}
  \Phi_{\rm BH,1.7}^{\frac{7p_{\rm tail}-16}{2p_{\rm tail}-5}}
  & (p_{\rm tail}>3).
 \end{cases}
\end{aligned}
\label{eq:radio_luminosity}
\end{equation}
Equation~\eqref{eq:radio_luminosity} explicitly relates the radio luminosity of the jet far from the black hole to the physical parameters at the jet base.

For comparison, we estimate the radio luminosity based on the BZ power given by \citep{Tchekhovskoy2010}
\begin{equation}
L_{\rm BZ}=\frac{\kappa}{4\pi}
\left(\frac{\Omega_H r_g}{c}\right)^2
\Phi_{\rm BH}^2 f(\Omega_H)\dot M c^2
\propto M_{\rm BH}\dot m\Phi_{\rm BH}^2,
\label{eq}
\end{equation}
where $\Omega_H=ac/(2r_h)$ is the horizon angular velocity, $f(\Omega_H)=1+1.38(\Omega_Hr_g/c)^2-9.2(\Omega_Hr_g/c)^4$ is the spin-dependent correction factor, and $\kappa$ depends on the magnetic field geometry. Assuming a constant radio conversion efficiency $\varepsilon_{\rm radio}$ and $\nu_{\rm syn}\propto B_{\rm em}$, we obtain $L_\nu^{\rm (BZ)}\approx\varepsilon_{\rm radio}L_{\rm BZ}/\nu_{\rm syn}$, which scales as
\begin{equation}
L_\nu^{\rm (BZ)}\propto M_{\rm BH}^{3/2}\dot m^{1/2}\Phi_{\rm BH}\varepsilon_{\rm radio}.
\label{eq:BZ_radio_scaling}
\end{equation}
For $p_{\rm tail}<3$, our lepton-loading model predicts much steeper dependencies of the radio luminosity on $\dot m$ and $\Phi_{\rm BH}$ than the BZ-based estimate.
This strong dependence originates from the sensitivity of pair production to the magnetic field strength near the black hole. Both $\Phi_{\rm BH}$ and $\dot m$ determine the magnetic field strength and hence the power dissipated through magnetic reconnection. Our lepton loading model suggests even modest variations in these parameters can lead to large differences in jet radio luminosity.

\subsection{Observational Indications: MAD/SANE States and Accretion Rates}
\label{sec:MAD_vs_SANE}

The strong dependence of our lepton loading model on $\Phi_{\rm BH}$ and $\dot m$ may explain the dichotomy in the radio loudness of AGN jets. To test this possibility, we compare our model predictions with observed radio luminosities. Our sample comprises 15 radio-loud AGNs with jets resolved on scales of $10^3$--$10^5\,r_g$ and 12 AGNs without spatially resolved jets (see Appendix~\ref{Appendix:reference}). Hereafter, we call these two groups ``strong jets'' 
and ``weak jets'', respectively. For the latter sources, the radio-emitting regions near the jet base are not spatially resolved, and we treat their observed radio core luminosities as upper limits on the jet luminosities. 

Figure~\ref{fig:Phi_BH_vs_obs} compares the observed mass-normalized radio luminosities with our model predictions for $f_{\rm rad}=1$, $p_{\rm tail}<3$, $a=0.9$, and $r_{\rm em}=5\times10^3r_g$. The gray dashed line shows the BZ-based estimate assuming $\varepsilon_{\rm radio}=5\times10^{-5}$ for comparison.
Remarkably, the radio luminosities of strong jets are broadly reproduced with magnetic fluxes characteristic of MADs \citep[$\Phi_{\rm BH}\sim30$--$90$;][]{Tchekhovskoy2011,Narayan2012,Ripperda2022}. In contrast, the upper limits for weak jets, except for Sgr~A*, are generally compatible with $\Phi_{\rm BH}\lesssim30$, characteristic of the SANE state. 
These results suggest that the radio loudness of AGN jets may be associated with differences in the magnetic flux accumulated near the black hole. VLBI core-shift measurements also indicate that the jet-launching regions of radio-loud AGNs contain the strong magnetic fields characteristic of the MAD state \citep{Zamaninasab2014}.

\begin{figure}[t]
\raggedleft
\includegraphics[width=\columnwidth]{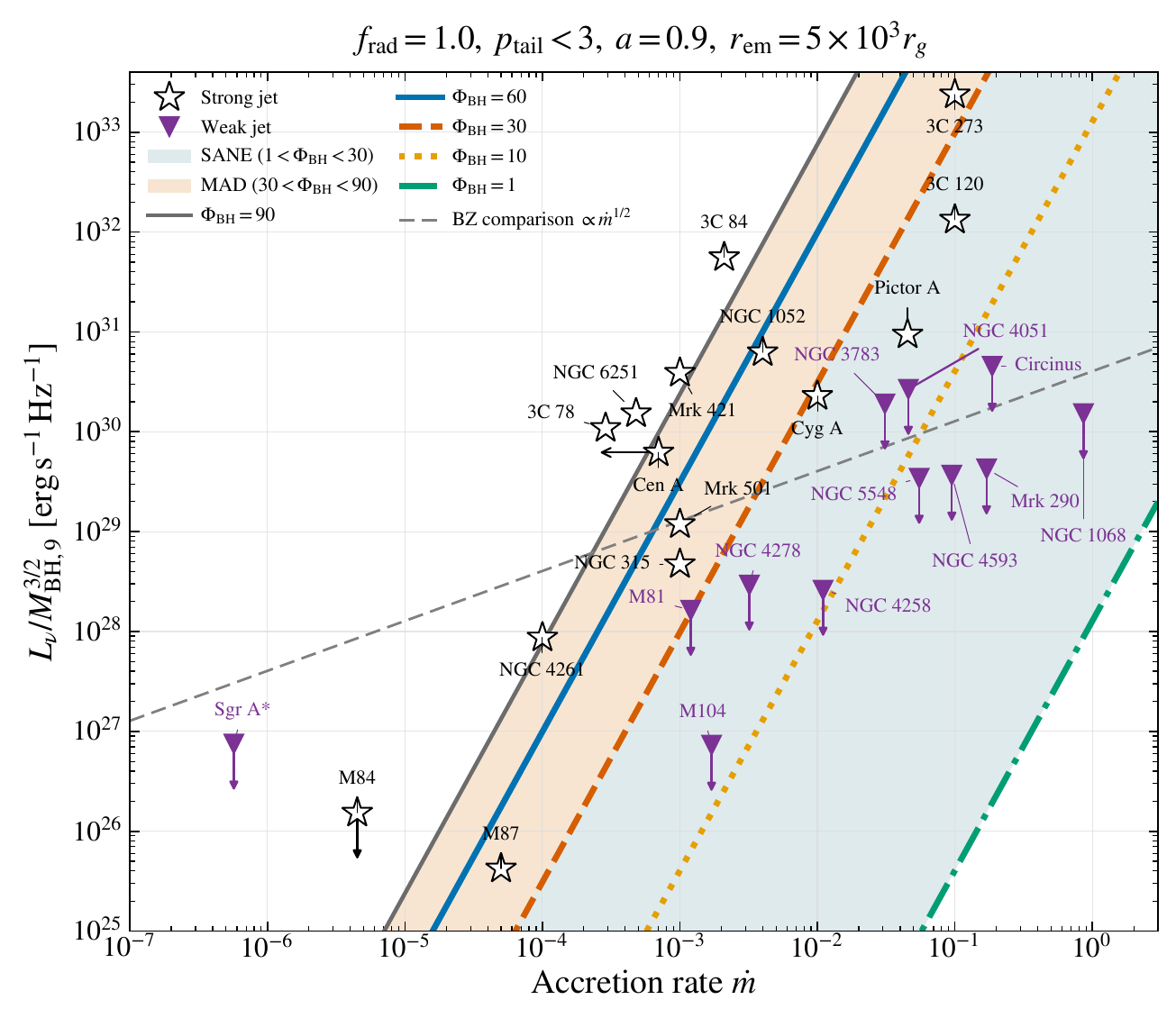}
\caption{Comparison between the observed radio luminosities of AGNs and the predictions of our model. We adopt $f_{\rm rad}=1$, $p_{\rm tail}<3$, $a=0.9$, and $r_{\rm em}=5\times10^{3}r_g$. The vertical axis shows the radio luminosity normalized by the black hole mass, $L_{\nu}/M_{\rm BH,9}^{3/2}$, while the horizontal axis shows the dimensionless accretion rate $\dot{m}$. The black stars represent radio-loud AGNs with spatially-resolved jets (strong jets), while the purple symbols represent AGNs without spatially-resolved jets (weak jets). The model curves correspond to $\Phi_{\rm BH}=1$, 10, 30, 60, and 90, as indicated in the legend. The shaded regions indicate the magnetic-flux ranges characteristic of SANE-like ($1\leq\Phi_{\rm BH}\leq30$) and MAD-like ($30\leq\Phi_{\rm BH}\leq90$) accretion states. The gray dashed line illustrates the BZ-based scaling assuming $\varepsilon_{\rm radio}=5\times10^{-5}$.}
\label{fig:Phi_BH_vs_obs}
\end{figure}

Event Horizon Telescope (EHT) polarimetric observations and infrared and X-ray flares suggest that Sgr~A* may be in a MAD state \citep{Dexter2020,Porth2021,Scepi2022,Ripperda2022,EHT2024SgrAPol}. Yet no prominent, persistent radio jet has been detected \citep[e.g.,][]{Issaoun2019,Cho2023}.
At the extremely low accretion rate of Sgr~A*, our model predicts inefficient lepton loading even in the MAD state.
Equation~\eqref{eq:radio_luminosity} gives a specific radio luminosity of $L_\nu\simeq2.6\times10^{18}\,{\rm erg\,s^{-1}\,Hz^{-1}}$ at $r_{\rm em}\approx10^3r_g$, corresponding to a flux density of $\simeq3.4\times10^{-2}\,{\rm mJy}$, which would be difficult to detect with current VLBI observations.
Our model can thus explain the nondetection of a persistent radio jet in Sgr~A* even if its accretion flow is in a MAD state \citep{Kimura2022}.

\section{Summary and Discussion}

We investigated lepton loading into black hole jets through pair production driven by magnetic reconnection near the black hole. Using general relativistic ray tracing, we systematically explored the parameter dependence of the pair-production rate.
Pair production occurs predominantly near the reconnection layer at the jet boundary, and the total rate depends only weakly on BH spin. For $p_{\rm tail}<3$, we derive a specific synchrotron luminosity of $L_\nu\propto M_{\rm BH}^{3/2}\dot{m}^{5/2}\Phi_{\rm BH}^{5}$. We find that the observed radio luminosities of strong jets are consistent with efficient lepton loading in MADs, whereas the upper limits for weak jets are generally compatible with the SANE state. Even in a MAD state, our model predicts the extremely low accretion rate of Sgr~A* leads to inefficient pair loading, consistent with the nondetection of a prominent radio jet.
These results suggest that magnetic flux accumulation and mass accretion regulate the radio loudness of AGN jets through lepton loading. 

Our model predicts a scarcity of bright radio jets at sufficiently low $\dot m$, even in MAD states. AGN jets should therefore be rare in the upper-left region of Figure~\ref{fig:Phi_BH_vs_obs}.
Future high-resolution VLBI observations with the next-generation EHT \citep[ngEHT;][]{ngEHT} and the Black Hole Explorer \citep[BHEX;][]{BHEX2024,BHEX2026} will enable measurements of the radio luminosities of AGN jets closer to the black hole. Combined with independent estimates of $\dot m$ and $\Phi_{\rm BH}$, these measurements could test the predicted scaling $L_\nu/M_{\rm BH}^{3/2}\propto\dot m^{5/2}\Phi_{\rm BH}^{5}$.

Recurrent high-energy flares and radio jet variability have been observed in M87 \citep{Abramowski2012,Hada2014,Algaba2024}. In MAD states, quasi-periodic magnetic flux eruptions drive magnetic reconnection near the BH \citep{Ripperda2022,Sridhar2025,Chow2026}, potentially producing high-energy flares from X-rays to GeV--TeV gamma rays \citep{Kimura2022,Hakobyan2023,Hakobyan2025}. Furthermore, the associated variations in $\Phi_{\rm BH}$ are expected to induce radio jet luminosity variability through changes in the lepton-loading rate. Since our model favors a MAD state for M87, these physical processes may naturally account for both observational features. Future coordinated high-energy monitoring and high-resolution VLBI observations of other AGNs could provide an independent test of our lepton-loading scenario and probe the physical conditions at the base of BH jets.


\begin{acknowledgments}
We would like to thank Keiichi Asada, Koki Kin, Shota Kisaka, Masanori Nakamura, Jongho Park, Hung-Yi Pu, Shuta J. Tanaka, and Yuh Tsunetoe for their useful comments. The numerical computations in this study are performed on the XD2000 at the National Astronomical Observatory of Japan, and Genkai at Kyushu University. This work was supported by Graduate Program on Physics for the Universe (GP-PU).
S.S.K. acknowledge support by JSPS KAKENHI 23H04899, 26K00733, 26K00696, and the Tohoku Initiative for Fostering Global Researchers for Interdisciplinary Sciences of MEXT’s Strategic Professional Development Program for Young Researchers.
\end{acknowledgments}

\appendix
\section{Analytical Derivation of the Scaling Law}\label{Appendix:analytic scaling}

We derive analytical scaling for the self-regulated
magnetization $\sigma$ and the total pair production rate $\dot N_\pm$.
Neglecting relativistic effects, we focus on pair production near the
magnetic reconnection layer and examine its dependence on the physical
parameters $(M_{\rm BH},\dot m,\Phi_{\rm BH},p_{\rm tail})$ at fixed
black hole spin $a$.
Throughout this derivation, we fix the reconnection rate $\beta_{\rm rec}$
and the dimensionless size of the emitting region $f_l=l_{\rm rec}/r_g$.
The emitting-region size $l_{\rm rec}$, magnetic field strength $B$,
and magnetic reconnection power $L_{\rm rec}$ satisfy
\begin{equation}
 l_{\rm rec}\propto r_g\propto M_{\rm BH},\qquad
 B\propto M_{\rm BH}^{-1/2}\dot m^{1/2}\Phi_{\rm BH},\qquad
 L_{\rm rec}\propto l_{\rm rec}^{2}B^{2}
 \propto M_{\rm BH}^{2}B^{2}.
 \label{eq:app_source}
\end{equation}

We adopt the broken power-law energy distribution given in
Equation~\eqref{eq:Photon_spectrum}, with
$E_{\gamma,\sigma}\propto B\sigma^2$ and constant $E_{\gamma,\rm syn}$.
The spectral energy distribution $E_\gamma L_{E_\gamma}$ peaks near
$E_{\gamma,\rm syn}$ for $p_{\rm tail}<3$ and near
$E_{\gamma,\sigma}$ for $p_{\rm tail}>3$,
where $L_{E_\gamma}$ is the luminosity per unit photon energy.
In the asymptotic limit $E_{\gamma,\sigma}\ll E_{\gamma,\rm syn}$,
the photon number density per logarithmic energy interval,
$n_\gamma(E_\gamma)$, for
$E_{\gamma,\sigma}<E_\gamma<E_{\gamma,\rm syn}$ can be written as
\begin{equation}
 n_\gamma(E_\gamma)
 \approx
 \frac{E_\gamma L_{E_\gamma}}
 {4\pi l_{\rm rec}^{2}cE_\gamma}
 \propto
 \frac{L_{\rm rec}}{l_{\rm rec}^{2}E_\gamma}
 \begin{cases}
  (E_\gamma/E_{\gamma,\rm syn})^{(3-p_{\rm tail})/2}
  & (p_{\rm tail}<3),\\[2pt]
  (E_\gamma/E_{\gamma,\sigma})^{(3-p_{\rm tail})/2}
  & (p_{\rm tail}>3).
 \end{cases}
 \label{eq:app_photons}
\end{equation}

We consider pair production dominated by photons on this high-energy
branch, with $E_{\gamma,\sigma}\lesssim m_ec^2$.
For a photon with energy $E_{\gamma,1}$, the dominant contribution
to pair production comes from collisions with photons of energy
$E_{\gamma,2}$ satisfying
$E_{\gamma,1}E_{\gamma,2}\approx(m_ec^2)^2$ \citep{Kimura2022,Oikawa2026}.
Approximating the cross section by a characteristic value and
neglecting these angular factors, the pair production rate per unit
volume scales as
\begin{equation}
 \dot n_\pm
 \propto n_\gamma(E_{\gamma,1})n_\gamma(E_{\gamma,2})
 \propto
 \begin{cases}
  B^4 & (p_{\rm tail}<3),\\[2pt]
  B^{p_{\rm tail}+1}\sigma^{2(p_{\rm tail}-3)}
  & (p_{\rm tail}>3).
 \end{cases}
 \label{eq:app_rate}
\end{equation}

The produced pair plasma is assumed to be advected away from the
production region, either outward into the jet or inward toward the
event horizon, on a timescale $t_{\rm adv}\propto r_g/c$.
Thus, in steady state, $n_\pm\sim\dot n_\pm t_{\rm adv}$.
The injection volume also scales as $r_g^3$.
The self-regulated magnetization and total pair production rate
therefore satisfy
\begin{equation}
 \sigma=\frac{B^2}{4\pi n_\pm m_ec^2}
 \propto\frac{B^2}{\dot n_\pm M_{\rm BH}},\qquad
 \dot N_\pm\propto\dot n_\pm r_g^3
 \propto\dot n_\pm M_{\rm BH}^{3}.
 \label{eq:app_closure}
\end{equation}
Combining Equations~\eqref{eq:app_source}, \eqref{eq:app_rate},
and~\eqref{eq:app_closure} yields
\begin{equation}
 \sigma\propto
 \begin{cases}
  \dot m^{-1}\Phi_{\rm BH}^{-2}
  & (p_{\rm tail}<3),\\[5pt]
  M_{\rm BH}^{\frac{p_{\rm tail}-3}{4p_{\rm tail}-10}}
  \dot m^{\frac{1-p_{\rm tail}}{4p_{\rm tail}-10}}
  \Phi_{\rm BH}^{\frac{1-p_{\rm tail}}{2p_{\rm tail}-5}}
  & (p_{\rm tail}>3),
 \end{cases}
 \label{eq:app_sigma}
\end{equation}
and
\begin{equation}
 \dot N_\pm\propto
 \begin{cases}
  M_{\rm BH}\dot m^{2}\Phi_{\rm BH}^{4}
  & (p_{\rm tail}<3),\\[5pt]
  M_{\rm BH}^{\frac{3p_{\rm tail}-7}{4p_{\rm tail}-10}}
  \dot m^{\frac{5p_{\rm tail}-11}{4p_{\rm tail}-10}}
  \Phi_{\rm BH}^{\frac{5p_{\rm tail}-11}{2p_{\rm tail}-5}}
  & (p_{\rm tail}>3).
 \end{cases}
 \label{eq:app_total}
\end{equation}
For $p_{\rm tail}<3$, the scaling exponents are independent of $p_{\rm tail}$. These analytical scalings reproduce the numerical results at fixed spin (Figure~\ref{fig:scaling law}).
In the limit $p_{\rm tail}\to\infty$, where the high-energy spectrum
becomes increasingly steep, Equation~\eqref{eq:app_sigma} reduces to
$\sigma\propto M_{\rm BH}^{1/4}\dot m^{-1/4}\Phi_{\rm BH}^{-1/2}$.
This scaling agrees with the result of photon spectrum with an exponential cutoff
(see Appendix~B of \citet{Kuze2024}).
In this limit, $E_{\gamma,\sigma}\gg m_ec^2$ leads to copious pair
production, and the resulting pair loading reduces the magnetization.
Conversely, when $E_{\gamma,\sigma}\ll m_ec^2$, pair production is
suppressed, and the upstream plasma escapes on a dynamical timescale,
increasing the magnetization.
This feedback regulates the spectral peak to
$E_{\gamma,\sigma}\sim m_ec^2$.

\begin{figure}[t]
\centering
\includegraphics[width=0.6\columnwidth]{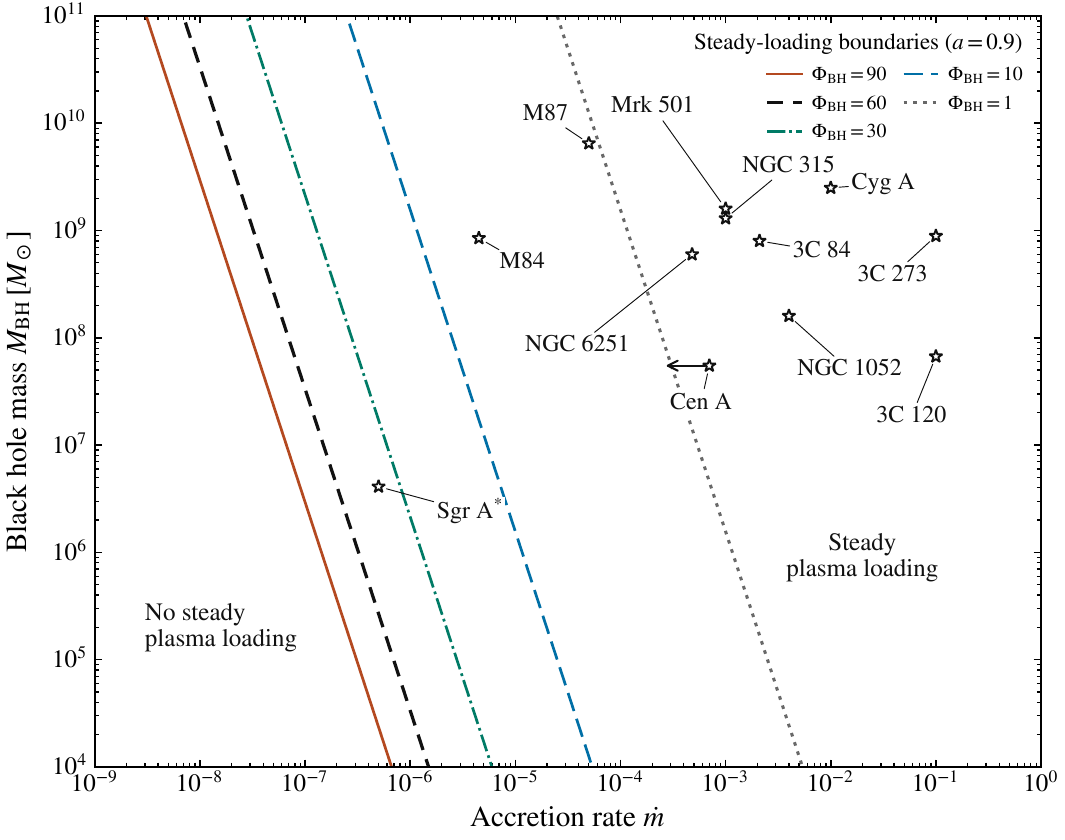}
\caption{Black hole mass–accretion rate parameter space for steady lepton loading, assuming $a=0.9$ and $p_{\rm tail}<3$. The curves indicate the steady-loading boundary for $\Phi_{\rm BH}=1,10,30,60$ and $90$, defined by $\sigma\approx\gamma_{\rm syn}$, which is consistent with the analytically derived scaling $M_{\rm BH}\propto\dot m^{-3}\Phi_{\rm BH}^{-6}$.}
\label{fig:mdot-M-luminosity}
\end{figure}

In the synchrotron emission model,
the number of radiating particles is given by $\dot N_\pm T_{\rm dur}$,
where $T_{\rm dur}=l_{\rm rec}/(\beta_{\rm rec}c)\propto M_{\rm BH}$
is the duration time scale of the reconnection.
The synchrotron power per radiating particle can be written as
$P_{\rm syn} = {B_{\rm em}\sigma_T\nu_{\rm syn}m_ec^2}/({3e})$, where $\nu_{\rm syn}$ is the characteristic synchrotron frequency, and $B_{\rm em}$ is the magnetic field strength at the emission radius $r_{\rm em}$. Assuming that the toroidal magnetic field dominates in the distant jet, we approximate the field strength as
$B_{\rm em} \simeq B_{H}
({r_{\rm em}\sin\theta_j}/{r_h})^{-1}$, where $\theta_j$ is the jet opening angle. At fixed observing frequency $\nu_{\rm syn}$ and the emitting region $r_{\rm em} \sin\theta_j/r_g$, we have $P_{\rm syn}\propto B$.
The synchrotron luminosity therefore scales as
\begin{equation}
 L_{\rm syn}
 \approx\dot N_\pm T_{\rm dur}P_{\rm syn}
 \propto
 \begin{cases}
  M_{\rm BH}^{3/2}\dot m^{5/2}\Phi_{\rm BH}^{5}
  & (p_{\rm tail}<3),\\[5pt]
  M_{\rm BH}^{\frac{5p_{\rm tail}-12}{4p_{\rm tail}-10}}
  \dot m^{\frac{7p_{\rm tail}-16}{4p_{\rm tail}-10}}
  \Phi_{\rm BH}^{\frac{7p_{\rm tail}-16}{2p_{\rm tail}-5}}
  & (p_{\rm tail}>3).
 \end{cases}
 \label{eq:app_radio}
\end{equation}

Finally, we consider the weak-cooling boundary $\sigma\approx\langle\gamma\rangle\approx\gamma_{\rm syn}$ as an approximate indicator of the boundary for steady magnetic reconnection \citep{Oikawa2026}.
Using $\gamma_{\rm syn}\propto B^{-1/2}$ and extrapolating the
asymptotic scaling of $\sigma$ for $p_{\rm tail}<3$ to this
boundary yields
$M_{\rm BH}\propto\dot m^{-3}\Phi_{\rm BH}^{-6}$. Figure~\ref{fig:mdot-M-luminosity} shows $M_{\rm BH}-\dot m$ parameter space for steady lepton loading, assuming $a=0.9$ and $p_{\rm tail}<3$. The curves indicates the numerically determined steady-loading boundary, which is consistent with the analytically derived scaling $M_{\rm BH}\propto\dot{m}^{-3}\Phi_{\rm BH}^{-6}$. In the parameter region to the left of this boundary, steady magnetic reconnection cannot be sustained, preventing continuous lepton loading into the jet. For Sgr~A*, the model predicts a steady-loading threshold of $\Phi_{\rm BH}\approx40$.

\begin{table*}[t]
\centering
\caption{Quantities for our AGN sample.
AGNs without spatially-resolved radio jet are marked with a dagger.}
\label{tab:agn_plot_sources}
\footnotesize
\setlength{\tabcolsep}{4pt}
\renewcommand{\arraystretch}{1.0}
\begin{tabular*}{\textwidth}{@{\extracolsep{\fill}}lcccc@{}}
\toprule
Source & $\nu$ & $M_{\rm BH}$ & Accretion rate $\dot{M}$ & $L_\nu^{\rm obs}$ \\
 & (GHz) & ($M_\odot$) & ($\dot{M}_{\rm Edd}$)& $(\mathrm{erg\,s^{-1}\,Hz^{-1}})$ \\
\midrule
M87           & 43  & $6.5\times10^9$ & $\sim5\times10^{-5}$   & $\sim7\times10^{26}$ \\
NGC 315       & 43  & $1.3\times10^9$ & $\sim10^{-3}$          & $\sim7\times10^{28}$ \\
Cygnus A      & 43  & $2.5\times10^9$ & $\sim10^{-2}$          & $\sim7\times10^{30}$ \\
3C 273        & 43  & $9.0\times10^8$ & $\sim0.1$             & $\sim2\times10^{33}$ \\
3C 120        & 86  & $6.3\times10^7$ & $\sim0.1$             & $\sim2\times10^{30}$ \\
NGC 1052      & 43  & $1.6\times10^8$ & $\sim4\times10^{-3}$   & $\sim4\times10^{29}$ \\
Centaurus A   & 228 & $5.5\times10^7$ & $\lesssim7\times10^{-4}$ & $\sim8\times10^{27}$ \\
M84           & 15 & $8.5\times10^8$ & $\sim4.5\times10^{-6}$ & $\lesssim1\times10^{26}$ \\
3C 84         & 15  & $8.0\times10^8$ & $\sim2.1\times10^{-3}$ & $\sim4\times10^{31}$ \\
NGC 6251      & 15  & $6.0\times10^8$ & $\sim4.8\times10^{-4}$ & $\sim7\times10^{29}$ \\
NGC 4261      & 15  & $1.6\times10^9$ & $\sim7\times10^{-5}$ & $\sim2\times10^{28}$ \\
Mrk 501       & 86  & $1.6\times10^9$ & $\sim10^{-3}$          & $\sim2\times10^{29}$ \\
Mrk 421       & 43  & $1.9\times10^8$ & $\sim10^{-3}$          & $\sim3\times10^{29}$ \\
Pictor A & 8.4 & $5.0\times10^8$ 
         & $\sim4.5\times10^{-2}$ & $\sim3.3\times10^{30}$ \\
3C 78    & 15  & $7.9\times10^8$ 
         & $\sim2.9\times10^{-4}$ & $\sim7.7\times10^{29}$ \\
\midrule
Sagittarius A*$^{\dagger}$
              & 221   & $4.1\times10^6$ & $\sim5\times10^{-7}$ & $\lesssim2\times10^{23}$ \\
Circinus$^{\dagger\ddagger}$
              & 98.73 & $1.7\times10^6$   & $\sim0.19$            & $\lesssim3\times10^{26}$ \\
NGC 4278$^{\dagger}$
              & 43    & $3.4\times10^8$   & $\sim3.2\times10^{-3}$ & $\lesssim7\times10^{27}$ \\
NGC 4051$^{\dagger\ddagger}$
              & 8.4   & $1.73\times10^6$  & $\sim4.6\times10^{-2}$ & $\lesssim2\times10^{26}$ \\
NGC 1068$^{\dagger\ddagger}$
              & 43    & $1.66\times10^7$  & $\sim0.86$            & $\lesssim3\times10^{27}$ \\
NGC 4258$^{\dagger}$
              & 22    & $3.98\times10^7$ & $\sim1.1\times10^{-2}$ 
              & $\lesssim2.1\times10^{26}$ \\
NGC 5548$^{\dagger}$
              & 8.4   & $9.78\times10^7$ & $\sim5.5\times10^{-2}$ 
              & $\lesssim1.1\times10^{28}$ \\
NGC 4593$^{\dagger}$
              & 5.87  & $1.8\times10^7$  & $\sim9.5\times10^{-2}$ 
              & $\lesssim8.9\times10^{26}$ \\
NGC 3783$^{\dagger}$
              & 1.6   & $2.8\times10^7$  & $\sim3.1\times10^{-2}$ 
              & $\lesssim8.9\times10^{27}$ \\
Mrk 290$^{\dagger}$
              & 4.9   & $3.5\times10^7$  & $\sim0.17$ 
              & $\lesssim2.8\times10^{27}$ \\
M81$^{\dagger}$
              & 43.86 & $4.77\times10^7$ & $\sim1.2\times10^{-3}$ 
              & $\lesssim1.7\times10^{26}$ \\
M104$^{\dagger}$
              & 12    & $6.6\times10^8$  & $\sim1.7\times10^{-3}$ 
              & $\lesssim3.9\times10^{26}$ \\
\bottomrule
\end{tabular*}

\tablecomments{
\footnotesize
References for the adopted quantities are as follows:
M87: $M_{\rm BH}$ from \citet{EHT2019_M87mass},
$\dot M$ from \citet{EHT2021_M87mdot},
and $L_\nu$ from \citet{Walker2018};
NGC~315: $M_{\rm BH}$ from \citet{Satyapal2005},
$\dot M$ from \citet{Ricci2022_NGC315},
and $L_\nu$ from \citet{Boccardi2021,park2021_NGC315};
Cygnus~A: $M_{\rm BH}$ from \citet{Tadhunter2003},
$\dot M$ from \citet{Lo2021_CygA},
and $L_\nu$ from \citet{Boccardi2016_CygA};
3C~273: $M_{\rm BH}$ from \citet{Peterson2004},
$\dot M$ from \citet{Garofalo2013_3C273},
and $L_\nu$ from \citet{Okino2022_3C273};
3C~120: $M_{\rm BH}$ and $\dot M$ from \citet{Noda2026}, and $L_\nu$ from \citet{Marscher2007};
NGC~1052: $M_{\rm BH}$ from \citet{Brenneman2009_NGC1252BHmass},
while $\dot M$ and $L_\nu$ are taken from \citet{Ricci2025};
Centaurus~A: $M_{\rm BH}$ from \citet{Neumayer2010_cenA},
while $\dot M$ and $L_\nu$ are taken from \citet{Janssen2021};
M84: $M_{\rm BH}$ from \citet{Walsh2010},
$\dot M$ from \citet{Bambic2023},
and $L_\nu$ from \citet{Fariyanto2025};
3C~84: $M_{\rm BH}$ from \citet{Scharw2013},
$\dot M$ from \citet{Li2016},
and $L_\nu$ from \citet{Nagai2012};
NGC~6251: $M_{\rm BH}$ from \citet{Ferrarese1999},
$\dot M$ from \citet{Melia2002},
and $L_\nu$ from \citet{Lister2019};
NGC~4261: $M_{\rm BH}$ from \citet{Ruffa2023},
$\dot M$ from \citet{Menezes2020},
and $L_\nu$ from \citet{Yan2023};
Mrk~501: $M_{\rm BH}$ from \citet{Barth2003},
$\dot M$ from \citet{Deng2021},
and $L_\nu$ from \citet{Giroletti2008};
Mrk~421: $M_{\rm BH}$ and $\dot M$ from \citet{Deng2021}, and $L_\nu$ from \citet{Piner2010};
Pictor~A: $M_{\rm BH}$ from \citet{Sikora2007},
$\dot M$ estimated from the X-ray luminosity reported
by \citet{Hardcastle2016}, and $L_\nu$ from
\citet{Angioni2019};
3C~78: $M_{\rm BH}$ and the X-ray luminosity used
to estimate $\dot M$ from \citet{He2024},
and $L_\nu$ from \citet{Lister2021};
Sagittarius A*: $M_{\rm BH}$ from \citet{EHT2022_SgrAmass},
$\dot M$ from \citet{EHT2022_SgrAmdot},
and the nuclear flux density from \citet{EHT2022SgrA_Lnu};
Circinus: $M_{\rm BH}$, $\dot{M}$, and the nuclear flux density from \citet{Goesaert2025};
NGC~4278: $M_{\rm BH}$ and the nuclear flux density from \citet{Boccardi2025}, and $\dot{M}$ from the
ADAF model of \citet{Nemmen2014};
NGC~4051: $M_{\rm BH}$ from \citet{Denney2009},
$\dot{M}$ from \citet{Vaughan2011},
and the nuclear flux density from \citet{King2011};
NGC~1068: $M_{\rm BH}$ from \citet{Gallimore2024},
$\dot{M}$ from \citet{GRAVITY2020_NGC1068},
and the flux density from \citet{Cotton2008}; NGC~4258: $M_{\rm BH}$ from \citet{Reid2019_NGC4258},
$\dot M$ from \citet{Szanecki2023},
and $L_\nu$ from \citet{Herrnstein1998};
NGC~5548: $M_{\rm BH}$ and $\dot M$ from \citet{Lu2022_NGC5548},
and the nuclear flux density from \citet{Wrobel2000};
NGC~4593: $M_{\rm BH}$ and $\dot M$ from \citet{DuWang2019},
and the nuclear flux density from \citet{Shuvo2022};
NGC~3783: $M_{\rm BH}$ and $\dot M$ from \citet{DuWang2019},
and the nuclear flux density from \citet{OrientiPrieto2010};
Mrk~290: $M_{\rm BH}$ and $\dot M$ from \citet{DuWang2019},
and the core flux density from \citet{Chen2023_PG};
M81: $M_{\rm BH}$ from \citet{Nguyen2026_M81},
$\dot M$ from \citet{Nemmen2014},
and $L_\nu$ from \citet{Jiang2018_M81};
M104: $M_{\rm BH}$ from \citet{Jardel2011},
$\dot M$ from \citet{Nemmen2014},
and $L_\nu$ from \citet{Yan2024_M104}.
}
\end{table*}

\section{Our AGN sample}
\label{Appendix:reference}

We select AGNs for which the specific radio luminosity $L_\nu$,
BH mass $M_{\rm BH}$, and accretion rate $\dot{M}$
have been measured or estimated in previous studies.
Our sample consists of 27 AGNs, including 15 strong-jet
sources and 12 weak-jet sources.
The strong-jet sources are M87, NGC~315, Cygnus~A, 
3C~273, 3C~120, NGC~1052, Centaurus~A, M84, 3C~84, 
NGC~6251, NGC~4261, Mrk~501, Mrk~421, Pictor~A, 
and 3C~78.
Their radio jets have been spatially resolved on scales
of approximately $10^3$--$10^5\,r_g$
\citep{Park2024}. The weak-jet sources are Sgr~A*, Circinus, NGC~4278,
NGC~4051, NGC~1068, NGC~4258, NGC~5548, NGC~4593,
NGC~3783, Mrk~290, M81, and M104.
The radio measurements for these sources do not 
isolate the jet contribution from the emission region at
$r_{\rm em}\sim10^3$--$10^5\,r_g$, and these sources are marked with a dagger in
Table~\ref{tab:agn_plot_sources}.
We use the measured nuclear or core luminosities as
conservative upper limits on the compact-jet contribution
at the corresponding observing frequencies.

For M87, NGC~315, Cygnus~A, NGC~1052, Centaurus~A,
M84, 3C~84, NGC~6251, NGC~4261, Mrk~501, Mrk~421,
Sgr~A*, NGC~4278, NGC~4258, M81, and M104,
the accretion rates are adopted from previous studies
based on accretion-flow modeling, including ADAF/RIAF
models, SED fitting, and GRMHD simulations.
For NGC~5548, NGC~4593, NGC~3783, and Mrk~290,
the mass accretion rates are estimated from the optical
continuum luminosities at 5100~\AA\ assuming a standard
thin accretion disk
\citep{Lu2022_NGC5548,DuWang2019}.
For 3C~273, 3C~120, Pictor~A, 3C~78, Circinus, NGC~4051, and NGC~1068,
the Eddington ratio, $L_{\rm bol}/L_{\rm Edd}$,
is used as a proxy for the dimensionless accretion rate.

\bibliography{sample701}{}
\bibliographystyle{aasjournalv7}



\end{document}